\documentclass[aps,prl,reprint,superscriptaddress,nofootinbib,floatfix]{revtex4-2}
\usepackage{amsmath,amssymb,bm}
\usepackage{booktabs}
\usepackage{orcidlink}
\usepackage{xcolor}
\usepackage{graphicx}
\usepackage{hyperref}
\definecolor{linkblue}{HTML}{0055DD} 
\hypersetup{
    colorlinks=true,
    allcolors=linkblue!!
}
\graphicspath{{output/figures/prl/}}

\begin{document}

\title{\textit{Ab Initio} Systematics of Nuclear Radiative Corrections to Superallowed Beta Decays: Implications for $V_{ud}$}

\author{A. N. Wu\,\orcidlink{0009-0003-3802-1501}}
\affiliation{State Key Laboratory of Heavy Ion Science and Technology, Institute of Modern Physics, Chinese Academy of Sciences, Lanzhou 730000, China}
\affiliation{School of Nuclear Science and Technology, University of Chinese Academy of Sciences, Beijing 100049, China}

\author{W. D. Wang\,\orcidlink{0009-0009-2551-2575}}
\affiliation{State Key Laboratory of Heavy Ion Science and Technology, Institute of Modern Physics, Chinese Academy of Sciences, Lanzhou 730000, China}
\affiliation{School of Nuclear Science and Technology, University of Chinese Academy of Sciences, Beijing 100049, China}

\author{K. H. Li\,\orcidlink{0009-0004-7467-8065}}
\affiliation{State Key Laboratory of Heavy Ion Science and Technology, Institute of Modern Physics, Chinese Academy of Sciences, Lanzhou 730000, China}
\affiliation{College of Physics, Henan Normal University, Xinxiang 453007, China}

\author{H. H. Li}
\affiliation{State Key Laboratory of Heavy Ion Science and Technology, Institute of Modern Physics, Chinese Academy of Sciences, Lanzhou 730000, China}

\author{L. Y. Shen\,\orcidlink{0009-0009-9762-8083}}
\affiliation{State Key Laboratory of Heavy Ion Science and Technology, Institute of Modern Physics, Chinese Academy of Sciences, Lanzhou 730000, China}
\affiliation{School of Nuclear Science and Technology, University of Chinese Academy of Sciences, Beijing 100049, China}

\author{J. G. Li\,\orcidlink{0000-0001-6002-7705}}
\email{jianguo\_li@impcas.ac.cn}
\affiliation{State Key Laboratory of Heavy Ion Science and Technology, Institute of Modern Physics, Chinese Academy of Sciences, Lanzhou 730000, China}
\affiliation{School of Nuclear Science and Technology, University of Chinese Academy of Sciences, Beijing 100049, China}
\affiliation{Southern Center for Nuclear-Science Theory (SCNT), Institute of Modern Physics, Chinese Academy of Sciences, Huizhou 516000, Guangdong Province, China}
\begin{abstract}

We present systematic \textit{ab initio} calculations of 
nuclear-structure-dependent radiative corrections (RCs) to 
superallowed $0^+\rightarrow0^+$ $\beta$ decays over a broad 
mass range from $^{10}$C to $^{74}$Rb. These corrections 
constitute a major source of uncertainty in precision tests 
of first-row Cabibbo--Kobayashi--Maskawa (CKM) unitarity.
We combine electroweak operators derived from effective 
field theory with the valence-space in-medium similarity 
renormalization group approach to evaluate these corrections. 
Calculations with two chiral nuclear interactions yield 
similar $\mathcal{F}t$ systematics consistent with the 
conserved vector current hypothesis, leading to $|V_{ud}|=0.97305(80)$ 
and $0.97350(92)$. These \textit{ab initio} nuclear 
structure calculations provide a microscopic perspective 
on the role of nuclear RCs in the 
extraction of $|V_{ud}|$ and precision tests of 
first-row CKM unitarity.

\end{abstract}
\maketitle

\textit{Introduction.---}
Superallowed $0^+\to0^+$ $\beta$ decays between
isobaric analogue states provide the most precise
determination of the up-down element $V_{ud}$ of the
Cabibbo--Kobayashi--Maskawa (CKM)
matrix~\cite{PhysRevLett.10.531,10.1143/PTP.49.652}.
This determination plays a central role in testing
first-row CKM unitarity, $|V_{ud}|^2+|V_{us}|^2+|V_{ub}|^2=1$.
The extraction of $V_{ud}$ from the measured comparative half-lives rests on the master formula~\cite{PhysRevC.102.045501}
\begin{equation}
\mathcal{F}t \equiv ft(1+\delta_R')
(1+\delta_{\mathrm{NS}}-\delta_C)
=
\frac{\mathcal{K}}{G_F^2|V_{ud}|^2(1+\Delta_R^V)},
\label{eq:master1}
\end{equation}
where $\mathcal{K}=\pi^3\ln2/m_e^5$, $\Delta_R^V$ and $\delta_R'$ are the transition-independent and transition-dependent radiative corrections (RCs), respectively~\cite{PhysRevD.100.013001,PhysRevLett.121.241804,PhysRevD.100.073008,PhysRevLett.96.032002,PhysRevLett.132.191901,PhysRevLett.57.1994,PhysRevD.35.3420}.
$\delta_C$ accounts for isospin-symmetry breaking, while $\delta_{\mathrm{NS}}$ denotes the RC~\cite{PhysRevLett.123.042503,PhysRevC.107.035503}, 
with both corrections sensitive to the underlying nuclear structure.
Dispersive analyses and lattice Quantum Chromodynamics (QCD) calculations have improved the determination of $\Delta_R^V$~\cite{PhysRevLett.121.241804,PhysRevLett.132.191901}.
The 2026 Particle Data Group (PDG) evaluation reports deficit of about $2\sigma$ in first-row CKM unitarity~\cite{PDG26Cabibbo}.
With nuclear-structure uncertainties now dominating the error budget of $V_{ud}$ extracted from superallowed $\beta$ decays, reliable theoretical evaluations of these corrections are crucial for interpreting this tension and probing possible physics beyond the Standard Model      ~\cite{PhysRevLett.125.111801,Belfatto2020,Crivellin2020,PhysRevD.108.115034,Crivellin2023,Cirigliano2024}.
$\delta_C$ has been extensively investigated and 
constrained by experimental data~\cite{PhysRevC.91.025501,
PhysRevC.92.055505,5gb3-q3lz,pwl4-7y27,PhysRevLett.112.102502,
PhysRevC.101.045501}, the nuclear-structure-dependent 
RC $\delta_{\mathrm{NS}}$ has received 
comparatively less theoretical attention. The present work focuses on the \textit{ab initio} evaluation of $\delta_{\mathrm{NS}}$.


Traditional evaluations of $\delta_{\mathrm{NS}}$ have largely relied on nuclear shell-model calculations~\cite{PhysRevD.41.166,BARKER1992501,TOWNER1992478}, in which
the theoretical treatment of RC involves separating contributions associated with Quantum Electrodynamics (QED), hadronic, and nuclear dynamics.
The approximations underlying this separation of scales remain an important source of theoretical uncertainty~\cite{universe9090422,GorchteinSeng2024}. Two complementary theoretical approaches have been developed to address nuclear RCs. The dispersive approach relates the axial $\gamma W$-box~\cite{PhysRevLett.121.241804,PhysRevD.100.013001} amplitude to nuclear response functions, providing insights into the roles of low-lying nuclear excitations, quasielastic nucleon contributions, and the energy dependence of RCs~\cite{PhysRevC.107.035503,GorchteinSeng2024}. In parallel, a multiscale effective field theory (EFT) formulation organizes RCs through systematic power counting and identifies the dominant effective operators~\cite{PhysRevLett.133.211801,PhysRevC.110.055502}.
Combined with advances in nuclear many-body theory~\cite{10.3389/fphy.2020.00379}, these developments have enabled \textit{ab initio} calculations of nuclear RCs. Within the dispersive framework, the nuclear Compton amplitude has been evaluated using the no-core shell model (NCSM) for the ${}^{10}\mathrm{C}\rightarrow{}^{10}\mathrm{B}$ transition~\cite{BARRETT2013131,PhysRevLett.134.012501}, while quantum Monte Carlo (QMC) calculations employing EFT-derived radiative operators have addressed the dominant corrections in ${}^{10}\mathrm{C}$ and ${}^{14}\mathrm{O}$ decays~\cite{PhysRevC.110.055502,l863-z5rj}. Although these calculations provide valuable benchmarks in light nuclei, the experimental data relevant to the extraction of $V_{ud}$ span a much broader mass range, from ${}^{10}\mathrm{C}$ to ${}^{74}\mathrm{Rb}$~\cite{PhysRevC.102.045501,PhysRevC.103.014324}. 
An open question is how the RCs evolve over this mass range and how strongly the heavier transitions influence the extraction of $|V_{ud}|$.

In this Letter, we employ the \textit{ab initio} valence-space in-medium similarity renormalization group (VS-IMSRG) many body approach~\cite{Stroberg2019,Hergert2016,Hergert2017,Stroberg2021} with two chiral nuclear interactions to evaluate the matrix elements of RC operators derived in EFT. 
From these matrix elements, we determine the  contribution to $\bar{\delta}_{\mathrm{NS}}$ for 13 superallowed Fermi transitions with parent nuclei ranging from $^{10}$C to $^{74}$Rb.
These systematic \textit{ab initio} calculations reveal the mass dependence and interaction sensitivity of $\bar{\delta}_{\mathrm{NS}}$ and their implications for the extraction of $V_{ud}$, providing a systematically improvable microscopic framework for controlling nuclear-structure uncertainties in precision tests of first-row CKM unitarity.

\textit{Theoretical framework.---}A microscopic evaluation of nuclear RCs requires a consistent treatment of electroweak (EW) processes across different energy scales and their interplay with nuclear many-body dynamics.  To this end, 
we employ the multiscale EFT of Refs.~\cite{PhysRevLett.133.211801,PhysRevC.110.055502} to describe EW corrections to superallowed $0^+\rightarrow0^+$ decays.
Within this framework, the Standard Model is matched onto low-energy charged-current interactions, combining perturbative QED and mixed QED--QCD evolution with nonperturbative hadronic matching~\cite{PhysRevD.108.053003}.
At nuclear scales, soft and potential photon contributions are encoded in effective transition operators, whereas ultrasoft photons generate the leading Coulomb and outer radiative factors~\cite{PhysRevLett.133.211801,PhysRevC.110.055502}.
Nuclear correlations enter through matrix elements of these operators between the initial and final states.
Matching and renormalization-group (RG) evolution connect the scales and resum the associated large logarithms.

With these contributions consistently incorporated, the inverse partial half-life for superallowed $0^+\rightarrow0^+$ decays can be expressed as~\cite{PhysRevC.110.055502}
\begin{align}
\frac{1}{t}
&=
\frac{G_F^2 |V_{ud}|^2}{\mathcal{K}}
\left[C_{\mathrm{eff}}^{(g_V)}(\mu)\right]^2
\left[1+\bar{\delta}'_R(\mu)\right]
\nonumber\\
&\quad\times
\left(1+\bar{\delta}_{\mathrm{NS}}\right)
\left(1-\bar{\delta}_C\right)
\bar{f}(\mu).
\label{eq:master2}
\end{align}
Although Eq.~\eqref{eq:master2} resembles the traditional formula~\eqref{eq:master1}, the EFT separation of scales leads to a different organization of RCs~\cite{PhysRevC.110.055502}.
The effective coefficient $C_{\mathrm{eff}}^{(g_V)}$ incorporates matching and RG evolution, with the latter resumming large logarithms associated with the separation of energy scales.
The correction $\bar{\delta}'_R$ denotes the spectrum-averaged outer RC defined in the EFT, and $\bar{f}$ is the phase-space factor incorporating the EFT Fermi function, recoil and atomic effects, and residual finite-size and shape corrections after subtracting contributions already accounted for by nuclear transition operators to avoid double counting.
The correction $\bar{\delta}_C$ accounts for isospin breaking in the Fermi matrix element and is identical to $\delta_C$ defined in Eq.~\eqref{eq:master1}.
The quantity $\bar{\delta}_{\mathrm{NS}}$ denotes the spectrum-averaged nuclear-structure-dependent RC, which, unlike $\delta_{\mathrm{NS}}$ in Eq.~\eqref{eq:master1}, also includes part of the finite-size and shape corrections traditionally assigned to the phase-space factor~\cite{PhysRevLett.133.211801,PhysRevC.110.055502}.
When all factors are consistently combined, the dependence on the renormalization scale $\mu$ cancels in the decay rate up to higher-order corrections.

Within the EFT framework~\cite{PhysRevC.110.055502}, we evaluate the nuclear-structure-dependent RC as the sum of an energy-independent contribution and a spectrum-averaged energy-dependent contribution, $\bar{\delta}_{\mathrm{NS}}=\delta_{\mathrm{NS}}^{(0)}+\overline{\delta_{\mathrm{NS}}^{E}}$.
We restrict our calculation to two-body EW transition operators.
For the energy-independent correction, we include the magnetic, spin--orbit, and contact contributions at order $\alpha$ and the two-body Fermi contribution at order $\alpha^2$,
\begin{align}
\delta_{\mathrm{NS}}^{(0)}
={}&\frac{2}{g_V(\mu_\pi)M_{\mathrm F}^{(0)}}
\sum_{N=p,n}
\Bigl[\alpha\Bigl(
M_{\mathrm{GT},N}^{\mathrm{mag}}
+M_{\mathrm T,N}^{\mathrm{mag}}
+M_{\mathrm{GT},N}^{\mathrm{CT}}
\nonumber\\
&\qquad
+M_{\mathrm{LS},N}\Bigr)
+\alpha^2 M_{\mathrm F,N}^{+}\Bigr].
\label{dNS0}
\end{align}
The normalization follows from interference with the leading Fermi amplitude, where $M_{\mathrm F}^{(0)}=\sqrt{2}$ for $T=1$ analogue transitions in the isospin limit and $g_V(\mu_\pi)$ is the nucleon vector coupling at the nuclear matching scale. 
The index $N=p,n$ labels the spectator nucleon. 
The labels F, GT, and T denote Fermi, Gamow–Teller, and tensor structures, respectively; mag, CT, and LS denote the magnetic, contact, and spin–orbit contributions to the nuclear matrix elements (NMEs).

The long-range magnetic and spin--orbit contributions correspond closely to the traditional $\delta_{\mathrm{NS},B}$ correction~\cite{PhysRevC.102.045501,TOWNER1992478}. 
The traditional approach regulates the short-distance behavior of these operators through nucleon axial and magnetic form factors~\cite{PhysRevD.41.166,BARKER1992501,TOWNER1992478}.
In EFT, two-nucleon contact operators renormalize the ultraviolet-sensitive magnetic contributions. We calculate the contact matrix elements for the proton and neutron spectator channels, keeping the dependence on the two independent low-energy constants (LECs), $g_{V1}^{NN}$ and $g_{V2}^{NN}$, explicit.
For the energy-dependent correction, we retain the dominant two-body Fermi contribution in the proton spectator channel. 
The pion-range contributions are small in light nuclei~\cite{PhysRevC.110.055502,l863-z5rj}. We also find them to be numerically small in the heavier nuclei examined here and omit them.
Averaging the Fermi contribution over the positron spectrum gives
\begin{equation}
\overline{\delta_{\mathrm{NS}}^{E}}
\simeq
-\frac{2\alpha R_A E_0}{g_V(\mu_\pi)M_{\mathrm F}^{(0)}}
\,\widetilde f_E\,M_{\mathrm F,p}^{E}.
\label{dNSE}
\end{equation}
Here $M_{\mathrm F,p}^{E}$ is the two-body Fermi NME for a proton spectator, evaluated with the radial function
normalized by $R_A=1.2A^{1/3}\,\mathrm{fm}$.
The endpoint $E_0=Q_{\mathrm{EC}}-m_e$ is the maximum total positron
energy for the branch. We evaluate the dimensionless kinematic factor
$\widetilde f_E=[\frac{4}{3}\langle E_e\rangle+\frac{1}{6}E_0
+\frac{1}{2}\langle m_e^2/E_e\rangle]/E_0$ using phase-space-weighted
averages over the positron total energy
$E_e$~\cite{PhysRevC.110.055502}. The explicit transition
operators are given in the Supplemental Material~\cite{SupplementalMaterial}.

\begin{figure*}[t]
    \centering
    \includegraphics[width=\textwidth]{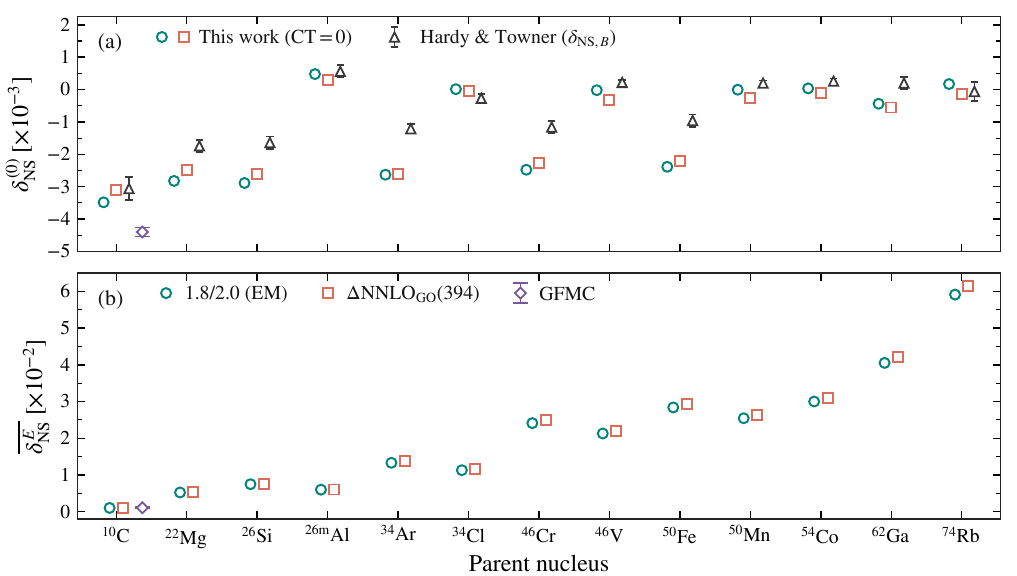}
\caption{Nuclear-structure-dependent RCs to superallowed $0^+\!\to 0^+$ decays. 
Open circles and squares show the VS-IMSRG results at $e_{\max}=12$ for the 1.8/2.0 (EM) and $\Delta\mathrm{NNLO}_{\mathrm{GO}}(394)$ interactions, respectively.
(a) Energy-independent correction $\delta_{\mathrm{NS}}^{(0)}$, with both contact couplings set to zero in the EFT calculations. Triangles show the Hardy--Towner magnetic and spin-orbit
contribution $\delta_{\mathrm{NS},B}$~\cite{PhysRevC.102.045501}.
(b) Energy-dependent two-body Fermi contribution.
For $^{10}$C, the diamond in each panel marks the midpoint of the range spanned by the four Green's function Monte Carlo (GFMC) results~\cite{l863-z5rj}.}
    \label{fig:deltaNS}
\end{figure*}

To calculate the NMEs $M_{a,N}^{\mathcal X}=\langle f|\mathcal V_{a,N}^{\mathcal X}|i\rangle$ between the isospin-symmetric initial and final states, we use the \textit{ab initio} VS-IMSRG~\cite{PhysRevLett.113.142501,PhysRevLett.118.032502,Stroberg2019,HERGERT2016165}. 
We perform the calculation separately with two chiral nuclear interactions~\cite{RevModPhys.81.1773,MACHLEIDT20111}, 1.8/2.0 (EM)~\cite{PhysRevC.83.031301} and $\Delta\mathrm{NNLO}_{\mathrm{GO}}(394)$~\cite{PhysRevC.102.054301}.
Both include nucleon--nucleon ($\mathrm{NN}$) and three-nucleon ($\mathrm{3N}$) forces.
Using the same RC operators with both interactions allows us to assess the interaction dependence of the corrections.
We implement the EFT-derived RC operators in \texttt{NuHamil}~\cite{Miyagi2023} and generate the matrix elements of the nuclear interactions and the RC operators in a harmonic-oscillator basis with $\hbar\omega=16\,\mathrm{MeV}$.
We use $e_{\mathrm{max}}=12$ for the single-particle space and $E_{3\mathrm{max}}=24$ for the three-body matrix elements. 
We employ ensemble normal ordering to account approximately for $3\mathrm{N}$ interactions among valence nucleons.
For each interaction, we use \texttt{IMSRG++}~\cite{IMSRGpp} to apply the same VS-IMSRG transformation to the Hamiltonian and RC operators, thereby incorporating correlations outside the valence space into the effective Hamiltonian and transition operators. 
We retain terms up to the normal-ordered two-body level throughout the evolution, as in the IMSRG(2) approximation. 
Finally, the effective Hamiltonian is diagonalized with the \texttt{KSHELL} code~\cite{SHIMIZU2019372} to obtain the parent and daughter wave functions used to evaluate the matrix elements of the evolved RC operators.
We combine the calculated NMEs with the measured partial half-lives. 
Following the strategy of Ref.~\cite{PhysRevC.110.055502}, we fit the two LECs and a common $\overline{\mathcal{F}t}$ to 11 transitions for each interaction and extract $|V_{ud}|$ from the fitted $\overline{\mathcal{F}t}$ (see Supplemental
Material~\cite{SupplementalMaterial}).

\textit{Results.---} Using the effective transition operators described above, we first examine the systematics of nuclear-structure-dependent RCs for the 13 superallowed transitions, 
as shown in Fig.~\ref{fig:deltaNS}. Panel (a) shows that the energy-independent correction $\delta_{\mathrm{NS}}^{(0)}$, evaluated with both contact couplings set to zero, exhibits a systematic dependence on the isospin projection $T_z$ of the parent nucleus.
The Hardy--Towner (HT) contribution $\delta_{\mathrm{NS},B}$ is also included for comparison, which exhibits the same ordering~\cite{PhysRevC.102.045501}, although $\delta_{\mathrm{NS}}^{(0)}$ additionally includes 
the order-$\alpha^2$ Fermi contribution.
At vanishing contact couplings, we obtain $\delta_{\mathrm{NS}}^{(0)}=-3.48\times10^{-3}$ and $-3.11\times10^{-3}$ for $^{10}$C with 1.8/2.0 (EM) and $\Delta\mathrm{NNLO}_{\mathrm{GO}}(394)$, respectively.
Both values are less negative than the GFMC results, which range from $-4.54\times10^{-3}$ to $-4.26\times10^{-3}$~\cite{l863-z5rj}.
The breakdown in Table~S3 of the Supplemental Material~\cite{SupplementalMaterial} shows that the proton-spectator magnetic Gamow--Teller term accounts for most of this difference.
Fig.~\ref{fig:deltaNS}(b) shows a pronounced increase in the energy-dependent Fermi contribution with mass number. 
For $^{10}$C, both interactions give approximately $1.0\times10^{-3}$, within the GFMC range of $[0.97,1.17]\times10^{-3}$~\cite{l863-z5rj}.
By $^{74}$Rb, the contribution reaches $5.91\times10^{-2}$ for 1.8/2.0 (EM) and $6.14\times10^{-2}$ for $\Delta\mathrm{NNLO}_{\mathrm{GO}}(394)$.
To trace the origin of this nearly sixtyfold increase, we factor the daughter charge $Z_d$ out of the Fermi matrix element.
For both interactions, the charge-normalized Fermi matrix element $-2M_{\mathrm{F},p}^{E}/(Z_d\sqrt{2})$ is about $20\%$ smaller in $^{74}$Rb than in $^{10}$C.
The increase in the correction thus primarily reflects the $Z_d R_A E_0\widetilde f_E$ scaling associated with the daughter charge, nuclear size, and decay kinematics~\cite{PhysRevC.110.055502}.
Across all 13 transitions and for both interactions, increasing the single-particle cutoff from $e_{\max}=10$ to 12 changes the energy-dependent Fermi contribution by at most $0.93\%$ and shifts
$\delta_{\mathrm{NS}}^{(0)}$ at vanishing contact couplings by less than $1.25\times10^{-4}$ in absolute terms.

\begin{figure}[t]
    \centering
    \includegraphics[width=\columnwidth]{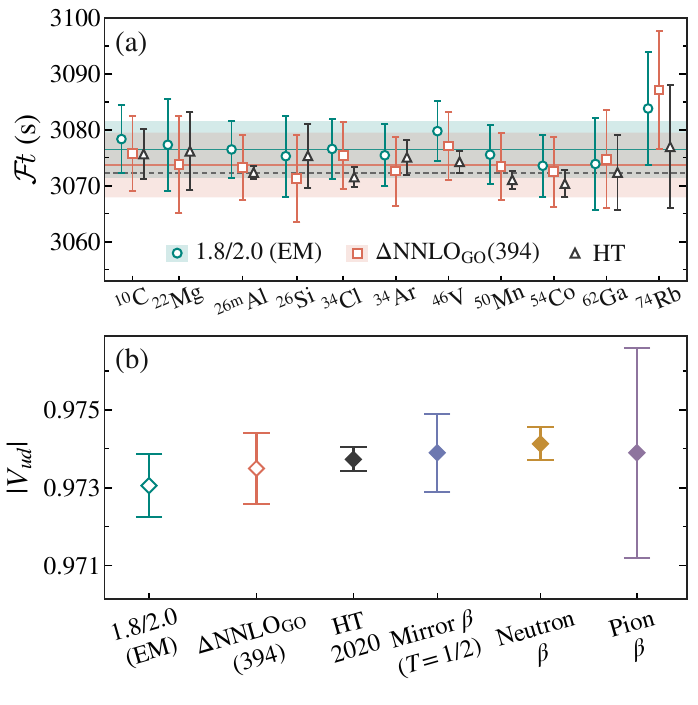}
\caption{(a) Corrected $\mathcal{F}t$ values. Solid lines and bands show
our global fits and $1\sigma$ uncertainties. The dashed line marks the HT average~\cite{PhysRevC.102.045501}.
(b) Fitted $|V_{ud}|$ (open diamonds) and determinations from HT, mirror~\cite{PhysRevD.103.113001}, neutron~\cite{PhysRevLett.127.162501,PhysRevLett.122.242501}, and pion $\beta$ decays~\cite{PDG26Cabibbo} (filled diamonds).}
    \label{fig:Vud}
\end{figure}

Under the conserved vector current (CVC) hypothesis, all superallowed $0^+\rightarrow0^+$ transitions between $T=1$ analogue states should yield a common $\mathcal{F}t$ value, as implied by Eqs.~\eqref{eq:master1} and \eqref{eq:master2}.
To examine this expectation, we combine our VS-IMSRG RCs with the experimental partial half-lives, transition energies, and recommended values of $\bar{\delta}_C$ from HT~\cite{PhysRevC.102.045501}.
The EFT phase-space and EW factors are evaluated at $\mu=2E_0$~\cite{PhysRevC.110.055502,SupplementalMaterial}. For each interaction, we jointly determine the common normalization and two short-range couplings by fitting the measured partial half-lives of 11 superallowed transitions (see Supplemental Material~\cite{SupplementalMaterial}).
Figure~\ref{fig:Vud}(a) shows the resulting $\mathcal{F}t$ values in the HT convention, $\mathcal{F}t_i=(2912.95\,\mathrm{s})/|V_{ud,i}^{\mathrm{EFT}}|^2$.
consistent with the CVC expectation. 
The fits yield $\chi^2=5.76$ and $7.65$ for 1.8/2.0 (EM) and $\Delta\mathrm{NNLO}_{\mathrm{GO}}(394)$, respectively, 
with eight degrees of freedom each. Both interactions reproduce similar $\mathcal{F}t$ systematics but yield different absolute normalizations: $3076.5(51)\,\mathrm{s}$ and $3073.7(58)\,\mathrm{s}$, respectively, compared with the HT average of $3072.24\,\mathrm{s}$.
Based on the results obtained with two interactions, we performed calculations for nuclei described by existing experimental data and verified that \(\mathcal{F}t\) is independent of \(A\), consistent with the CVC expectation.
The corresponding values of $|V_{ud}|$ are $0.97305(80)$ and $0.97350(92)$ for the 1.8/2.0 (EM) and $\Delta\mathrm{NNLO}_{\mathrm{GO}}(394)$ interactions, 
respectively. With identical $\bar{\delta}_C$, phase-space, and EW inputs, the difference of $4.4\times10^{-4}$ 
reflects the interaction dependence of the nuclear RCs after fitting the short-range couplings.
As shown in Fig.~\ref{fig:Vud}(b), both results are consistent with the HT determination of $0.97373(31)$~\cite{PhysRevC.102.045501} and with 
independent extractions from mirror~\cite{PhysRevD.103.113001}, neutron~\cite{PhysRevLett.127.162501,PhysRevLett.122.242501}, and pion $\beta$ decays~\cite{PDG26Cabibbo}.

\begin{figure}[t]
    \centering
    \includegraphics[width=\columnwidth]{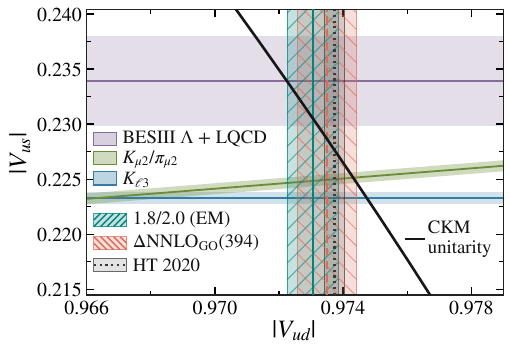}
\caption{First-row CKM constraints in the $(|V_{ud}|,|V_{us}|)$ plane.
Vertical bands show our fits and the HT determination~\cite{PhysRevC.102.045501}
with fit and total uncertainties, respectively. Horizontal bands denote
$K_{\ell3}$~\cite{PDG26Cabibbo} and BESIII $\Lambda$ decay with lattice-QCD
form factors~\cite{BESIIILambda26}. The diagonal band denotes
$K_{\mu2}/\pi_{\mu2}$~\cite{PDG26Cabibbo}. All bands show $1\sigma$
intervals. The black curve gives CKM unitarity for $|V_{ub}|^2=1.7\times10^{-5}$.}
    \label{fig:ckm}
\end{figure}

Having extracted $|V_{ud}|$ from the common $\mathcal{F}t$ values, we now examine how the interaction dependence and associated uncertainties affect the test of first-row CKM unitarity. Fig.~\ref{fig:ckm} compares our nuclear determinations of $|V_{ud}|$ with complementary constraints from meson and baryon decays.
Combining our results with $|V_{us}|$ from $K_{\ell3}$ decays yields unitarity deficits of $2.1\sigma$ and $1.3\sigma$ for the 1.8/2.0 (EM) and $\Delta$NNLO$_{\mathrm{GO}}$(394) interactions, respectively, which decrease to $1.6\sigma$ and $0.9\sigma$ when using the $K_{\mu2}/\pi_{\mu2}$ constraint.
Although our smaller central values of $|V_{ud}|$ enhance the unitarity deficit relative to the HT evaluation, the larger fit uncertainties reduce its statistical significance.
A qualitatively different picture emerges when using the recent BESIII determination of $|V_{us}|=0.2339(41)$ from semileptonic $\Lambda$ decays combined with lattice-QCD form factors~\cite{BESIIILambda26}. 
Both nuclear determinations then yield positive central values of $\Delta_{\mathrm{CKM}}\equiv |V_{ud}|^2+|V_{us}|^2+|V_{ub}|^2-1$, consistent with unitarity within $0.6\sigma$ and $1.0\sigma$, respectively, based on the quoted fit uncertainties and neglecting correlations. 
These results highlight the sensitivity of both the magnitude and sign of the inferred unitarity deviation to nuclear RCs and the choice of $|V_{us}|$ input. A definitive assessment of the Cabibbo angle anomaly therefore requires improved theoretical control of nuclear RCs and consistent independent determinations of $|V_{us}|$.

\textit{Summary.---}We have combined EFT-derived EW operators with the VS-IMSRG to investigate nuclear-structure-dependent RCs to superallowed Fermi transitions. 
Calculations with two chiral interactions reveal similar isospin and mass dependences of the RCs and yield $\mathcal{F}t$ 
systematics consistent with the CVC hypothesis, but 
different absolute normalizations for the extraction 
of $|V_{ud}|$. Combining our extracted $|V_{ud}|$ with kaon decay constraints yields a deficit in first-row CKM unitarity, whereas using $|V_{us}|$ from BESIII hyperon decay measurements leads to a positive deviation. These results highlight the sensitivity of the Cabibbo angle anomaly to both nuclear RCs and independent determinations of $|V_{us}|$.

\textit{Acknowledgments.---}We thank T. Miyagi, R. Z. Hu, S. Zhang, Q. Yuan and P. Y. Wang for useful discussions.
This work has been supported by the National Key R\&D Program of China under Grant No. 2023YFA1606403;
The National Natural Science Foundation of China under Grant Nos. 12347106, 12675161, 12647103, 12405141, 12441506, 
12575124, and 12375123.
The numerical calculations in this paper have been done at Hefei Advanced Computing Center.

\textit{Data availability.---}The numerical results, figure data, and the inputs
to the global fits are publicly available on Zenodo~\cite{WuZenodoData}.

\textit{Note added.}---Very recently, Novario \textit{et al.}~\cite{Novario2026a,Novario2026b} employed the coupled-cluster method to calculate nuclear radiative corrections to superallowed $\beta$ decays within the EFT framework.

\bibliography{references}

\clearpage

\onecolumngrid
\renewcommand{\thetable}{S\arabic{table}}
\renewcommand{\thefigure}{S\arabic{figure}}
\renewcommand{\theequation}{S\arabic{equation}}
\begin{center}
{\large\bfseries Supplemental Material for:
\textit{Ab Initio} Systematics of Nuclear Radiative Corrections\\
to Superallowed Beta Decays: Implications for $V_{ud}$\par}
\vspace{0.7\baselineskip}
A. N. Wu\orcidlink{0009-0003-3802-1501}\textsuperscript{1,2}, 
W. D. Wang\orcidlink{0009-0009-2551-2575}\textsuperscript{1,2},
K. H. Li\orcidlink{0009-0004-7467-8065}\textsuperscript{1,3}, 
H. H. Li\textsuperscript{1},
L. Y. Shen\orcidlink{0009-0009-9762-8083}\textsuperscript{1,2},
and J. G. Li\orcidlink{0000-0001-6002-7705}\textsuperscript{1,2,4,\href{mailto:jianguo_li@impcas.ac.cn}{*}}\par
\vspace{0.2\baselineskip}
{\small\itshape
\textsuperscript{1}State Key Laboratory of Heavy Ion Science and Technology,\\
Institute of Modern Physics, Chinese Academy of Sciences, Lanzhou 730000, China\\
\textsuperscript{2}School of Nuclear Science and Technology, University of Chinese Academy of Sciences, Beijing 100049, China\\
\textsuperscript{3}College of Physics, Henan Normal University, Xinxiang 453007, China\\
\textsuperscript{4}Southern Center for Nuclear-Science Theory (SCNT), Institute of Modern Physics,\\
Chinese Academy of Sciences, Huizhou 516000, Guangdong Province, China\par}
\end{center}
\twocolumngrid
\setcounter{equation}{0}
\renewcommand{\theequation}{S\arabic{equation}}
\setcounter{figure}{0}
\renewcommand{\thefigure}{S\arabic{figure}}
\setcounter{table}{0}
\renewcommand{\thetable}{S\arabic{table}}
\ifdefined\theHequation
\renewcommand{\theHequation}{supp.\arabic{equation}}
\renewcommand{\theHfigure}{supp.\arabic{figure}}
\renewcommand{\theHtable}{supp.\arabic{table}}
\fi
\section{Nuclear radiative corrections}
\subsection{radiative corrections operators}
We adopt the two-body operators of
Refs.~\cite{PhysRevC.110.055502,l863-z5rj} and define the transition matrix elements between the initial and final isospin-symmetric analogue states as
\begin{equation}
  M_{a,N}^{\mathcal X}
  = \langle f | \mathcal V_{a,N}^{\mathcal X} | i \rangle .
  \label{eq:sm_nme}
\end{equation}
The index $a\in \{\mathrm{F},\mathrm{GT},\mathrm{T},\mathrm{LS}\}$
labels the Fermi, Gamow--Teller, tensor, and spin- orbit structures, respectively. The superscript $\mathcal X$ distinguishes contributions with the same spin structure, such as the magnetic and contact GT terms. The index $N=p,n$ specifies the spectator nucleon.
For $\beta^+$ decay, we use $\tau^-|p\rangle=|n\rangle$ and
$P_{p,n}=(1\pm\tau^3)/2$, with $\tau^3|p\rangle=|p\rangle$.
We write $\mathbf r_{jk}=\mathbf r_j-\mathbf r_k$,
$r_{jk}=|\mathbf r_{jk}|$, and
$\hat{\mathbf r}=\mathbf r_{jk}/r_{jk}$. The two-body operators are
\begin{equation}
  \mathcal{V}_{\mathrm{F},N}^{\mathcal{X}}
  = \sum_{j<k} h_{\mathrm{F},N}^{\mathcal{X}}(r_{jk})
    \bigl[\tau^{-(j)}P_N^{(k)} + (j\leftrightarrow k)\bigr],
\end{equation}
\begin{equation}
  \mathcal{V}_{\mathrm{GT},N}^{\mathcal{X}}
  = \sum_{j<k} h_{\mathrm{GT},N}^{\mathcal{X}}(r_{jk})
\boldsymbol{\sigma}^{(j)}\!\cdot\!\boldsymbol{\sigma}^{(k)}
    \bigl[\tau^{-(j)}P_N^{(k)} + (j\leftrightarrow k)\bigr],
\end{equation}
\begin{equation}
  \mathcal{V}_{\mathrm{T},N}^{\mathcal{X}}
  = \sum_{j<k} h_{\mathrm{T},N}^{\mathcal{X}}(r_{jk})
    S^{(jk)}(\hat{\mathbf{r}})
    \bigl[\tau^{-(j)}P_N^{(k)} + (j\leftrightarrow k)\bigr],
\end{equation}
\begin{align}
  \mathcal{V}_{\mathrm{LS},N}
  = &\sum_{j<k} h_{\mathrm{LS},N}(r_{jk})
    \Bigl[
      \tau^{-(j)}P_N^{(k)}
      \bigl(\mathbf{L}_{jk}-\mathbf{L}_{jk}^{\mathrm{CM}}\bigr)
      \!\cdot\!\boldsymbol{\sigma}^{(j)}\notag\\
      &+ (j\leftrightarrow k)
    \Bigr].
\end{align}
The exchange $j\leftrightarrow k$ acts on the entire term in brackets that precedes it. The tensor operator is
\begin{equation}
  S^{(jk)}(\hat{\mathbf r})
  = 3(\boldsymbol{\sigma}^{(j)}\!\cdot\!\hat{\mathbf r})
     (\boldsymbol{\sigma}^{(k)}\!\cdot\!\hat{\mathbf r})
    -\boldsymbol{\sigma}^{(j)}\!\cdot\!\boldsymbol{\sigma}^{(k)}.
\end{equation}
The orbital factors in the spin--orbit term are
\begin{equation}
  \mathbf L_{jk}
  = -\frac{i}{2}\mathbf r_{jk}\times
    (\boldsymbol{\nabla}_j-\boldsymbol{\nabla}_k)
\end{equation}
and
\begin{equation}
  \mathbf L_{jk}^{\mathrm{CM}}
  = -\frac{i}{2}\mathbf r_{jk}\times
    (\boldsymbol{\nabla}_j+\boldsymbol{\nabla}_k).
\end{equation}
Before regularization, the magnetic and spin--orbit radial functions
are~\cite{PhysRevC.110.055502,l863-z5rj}
\begin{equation}
  h_{\mathrm{GT},p}^{\mathrm{mag}}(r)
  =4h_{\mathrm T,p}^{\mathrm{mag}}(r)
  =\frac{g_A}{3m_N r}(1+\kappa_p),
\end{equation}
\begin{equation}
  h_{\mathrm{GT},n}^{\mathrm{mag}}(r)
  =4h_{\mathrm T,n}^{\mathrm{mag}}(r)
  =\frac{g_A}{3m_N r}\kappa_n,
\end{equation}
\begin{equation}
  h_{\mathrm{LS},p}(r)=\frac{g_A}{2m_N r},
  \qquad h_{\mathrm{LS},n}(r)=0.
\end{equation}
Here $m_N$ is the average nucleon mass, and $\kappa_p$ and $\kappa_n$
are the anomalous magnetic moments of the proton and neutron, respectively.
The order-$\alpha^2$ and energy-dependent two-body Fermi contributions
have radial functions
\begin{equation}
  h_{\mathrm F,p}^{+}(r)=-\ln(r\Lambda_{\mathrm{sub}}),
  \qquad h_{\mathrm F,n}^{+}(r)=0,
\end{equation}
\begin{equation}
  h_{\mathrm F,p}^{E}(r)=-\frac{r}{2R_A},
  \qquad h_{\mathrm F,n}^{E}(r)=0,
\end{equation}
respectively. We use $\Lambda_{\mathrm{sub}}=R_A^{-1}$ with
$R_A=1.2A^{1/3}~\mathrm{fm}$.
As discussed by King \textit{et al.}~\cite{l863-z5rj}, C.-Y.~Seng
identified a sign error in the Fourier transform of the spin--orbit
term in Ref.~\cite{PhysRevC.110.055502}, and S.~Novario pointed out
that the pair center-of-mass term can contribute to nuclear many-body
matrix elements. We use the corrected sign of $h_{\mathrm{LS},p}(r)$
and retain the term proportional to $\mathbf L_{jk}^{\mathrm{CM}}$.

\subsection{Phase-space factors and electroweak evolution}
\label{sec:sm_phase_space}

\emph{Phase-space averages.}---For each superallowed positron branch,
the total positron energy \(E\) ranges from \(m_e\) to
\(E_0=Q_{\rm EC}-m_e\), where \(Q_{\rm EC}\) is the branch-specific
decay energy. With \(p=\sqrt{E^2-m_e^2}\), we use a common spectral
weight to evaluate \(\bar f\), \(\bar\delta'_R\), and
\(\widetilde f_E\)~\cite{PhysRevC.110.055502},
\begin{align}
  w(E,\mu)
  &=pE(E_0-E)^2\,\widetilde C(E)\,\bar F(\beta,\mu),
  \nonumber\\
  \bar f(\mu)
  &=\frac{1}{m_e^5}\int_{m_e}^{E_0}dE\,w(E,\mu),
  \nonumber\\
  \langle X\rangle_\mu
  &=\frac{\displaystyle\int_{m_e}^{E_0}dE\,w(E,\mu)X(E)}
          {\displaystyle\int_{m_e}^{E_0}dE\,w(E,\mu)} .
  \label{eq:sm_spectrum}
\end{align}
For positron emission, the EFT Fermi function is
\begin{align}
  \bar F(\beta,\mu)
  &=\frac{8\eta}{1+\eta}
    \frac{e^{\pi y}|\Gamma(\eta+iy)|^2}{\Gamma(2\eta+1)^2}
    \left(\frac{2p}{\mu}e^{1/2-\gamma_E}\right)^{2(\eta-1)},
  \label{eq:sm_fermi_function}
\end{align}
where \(\beta=p/E\), \(\eta=\sqrt{1-\alpha^2Z^2}\),
\(y=-\alpha Z/\beta\), and \(Z\) is the daughter charge number.
Here \(\alpha=\alpha_\chi(\mu)\) denotes the running coupling in the
\(\overline{\mathrm{MS}}_\chi\) scheme.

We use the spectral shape of Appendix~G of
Ref.~\cite{PhysRevC.110.055502},
\begin{equation}
  \widetilde C(E)=C^{\rm sub}(Z,E)L_0^{\rm sub}(Z,E)
                  U(Z,E)S(Z,E)r(Z,E).
  \label{eq:sm_shape}
\end{equation}
The subtractions in \(C^{\rm sub}\) and \(L_0^{\rm sub}\) remove the
finite-size contributions already included in the EFT amplitudes.
The factors \(U\), \(S\), and \(r\) account for deviations from a
uniform charge distribution, atomic screening, and atomic overlap,
respectively. With \(x=E/E_0\), the subtracted weak shape factor is
\begin{equation}
  C^{\rm sub}
  =1+(E_0R_W)^2
  \left[-\frac15+\frac{4x}{15}
        +\frac{2m_e^2}{15EE_0}-\frac{4x^2}{15}\right].
  \label{eq:sm_weak_shape}
\end{equation}
For each daughter, we approximate the weak radius by the equivalent
uniform charge radius, \(R_W=R=\sqrt{5/3}\,r_{\rm ch,d}\).

The outer radiative correction is obtained by averaging the
subtracted Sirlin function [Eqs.~(64)--(66) of
Ref.~\cite{PhysRevC.110.055502}],
\begin{equation}
  \bar{\delta}'_R(\mu)
  =\frac{\alpha_\chi(\mu)}{2\pi}
   \left[\frac32\ln\frac{\mu^2}{m_e^2}+\frac54
         +\langle\hat g(E,E_0)\rangle_\mu\right].
  \label{eq:sm_outer}
\end{equation}
Writing \(q=E_0-E\) and
\(L_\beta=\ln[(1+\beta)/(1-\beta)]\), we have
\begin{align}
  \hat g(E,E_0)={}&-\frac34+
  \left(1+\beta^2+\frac{q^2}{12E^2}\right)\frac{L_\beta}{\beta}
  \nonumber\\
  &+4\left(\frac{L_\beta}{2\beta}-1\right)
       \left(\ln\frac{2q}{m_e}-\frac32+\frac{q}{3E}\right)
  \nonumber\\
  &-\frac{1}{\beta}
    \left[4\,\operatorname{Li}_2\!
       \left(\frac{2\beta}{1+\beta}\right)+L_\beta^2\right].
\end{align}

\emph{Energy-dependent Fermi contribution.}---The same spectral
weight determines the coefficient of the energy-dependent Fermi
matrix element. From Eqs.~(98)--(99) of
Ref.~\cite{PhysRevC.110.055502},
\begin{equation}
  \widetilde f_E(\mu)=\frac{1}{E_0}
  \left[\frac43\langle E\rangle_\mu+\frac{E_0}{6}
       +\frac12\left\langle\frac{m_e^2}{E}\right\rangle_\mu\right].
  \label{eq:sm_fE}
\end{equation}
We use the positron-emission sign of Eq.~(9) of
Ref.~\cite{l863-z5rj}, the radial kernel
\(h^E_{\mathrm F,p}(r)=-r/(2R_A)\), and the analogue-state phase
convention \(M_{\mathrm F}^{(0)}=+\sqrt{2}\). In this convention,
the signed coefficient \(C_E\) multiplying the dimensionless
matrix element \(M_{\mathrm F,p}^{E}\) is
\begin{align}
  \left.\overline{\delta_{\mathrm{NS}}^{E}}\right|_{\mathrm F}
  &= C_E(\mu)\,M_{\mathrm F,p}^{E}, \nonumber\\
  C_E(\mu)
  &=-\frac{2\alpha_{\rm OS}}
          {g_V(M_{\pi^\pm})\,M_{\mathrm F}^{(0)}}
     \frac{R_AE_0}{\hbar c}\,\widetilde f_E(\mu).
  \label{eq:sm_CE}
\end{align}
Here \(R_A=1.2A^{1/3}\,\mathrm{fm}\) is the operator normalization
radius. For this prefactor we retain the values used to generate the
nuclear operators, \(\alpha_{\rm OS}^{-1}=137.035999084\) and
\(g_V(M_{\pi^\pm})=1.01494\). Equation~(97) of
Ref.~\cite{PhysRevC.110.055502} writes the latter coupling at the
nuclear matching scale \(\mu_\pi\). For \(^{10}\mathrm C\), our
prescription gives \(\widetilde f_E=1.104869\) and
\(C_E=-2.05624\times10^{-4}\) at \(\mu=2E_0\).

\emph{Electroweak evolution.}---To obtain the nuclear vector Wilson coefficient \(C_{\rm eff}^{(g_V)}(\mu)\), we first evolve the single-nucleon coupling \(g_V(M_{\pi^\pm})=1.01494(12)\) from the charged-pion mass to the nuclear matching scale
\(\mu_\pi\)~\cite{PhysRevC.110.055502}. 
For the nuclei considered here, this evolution crosses the muon threshold,
\begin{align}
  g_V(\mu_\pi)
  =\widetilde U(\mu_\pi,m_\mu)\,
    \widetilde U(m_\mu,M_{\pi^\pm})\,g_V(M_{\pi^\pm}).
  \label{eq:sm_gv_running}
\end{align}
Where $\mu_\pi=\frac{\hbar c}{R}\,e^{1/2-\gamma_E}$, at \(\mu_\pi\), we match the single-nucleon amplitude onto the nuclear
Fermi amplitude. For positron emission, Eqs.~(43), (48), and (57) of
Ref.~\cite{PhysRevC.110.055502} give, in our normalization,
\begin{align}
  \frac{C_{\rm eff}^{(g_V)}(\mu_\pi)}{g_V(\mu_\pi)}
  =&1-\frac{\alpha_\pi^2}{2}
    \bigg[Z\left(2\ell-\frac{13}{8}+2\gamma_E\right)
    \nonumber\\
  &
    +Z(Z-1)\left(\ell+\gamma_E-\frac34\right)\bigg],
  \label{eq:sm_matching}
\end{align}
where \(\alpha_\pi=\alpha_\chi(\mu_\pi)\),
\(\ell=\ln(\mu_\pi/\Lambda)\), and \(\Lambda=\hbar c/R_A\).

Below \(\mu_\pi\), ultrasoft photons couple to the nuclear charge.
The resulting \(Z\)-dependent anomalous dimension governs the
evolution to the external lepton scale [see Eqs.~(55)--(58) of
Ref.~\cite{PhysRevC.110.055502}],
\begin{align}
  \frac{d C_{\rm eff}^{(g_V)}(\mu)}{d\ln\mu}
  &=\gamma_Z(\alpha)\,C_{\rm eff}^{(g_V)}(\mu), \nonumber\\
  \gamma_Z(\alpha)
  =\widetilde\gamma_0\frac{\alpha}{\pi}
    +\widetilde\gamma_1&\left(\frac{\alpha}{\pi}\right)^2
    +\sqrt{1-\alpha^2 Z(Z+1)}-1, \nonumber\\
  \widetilde\gamma_0=-\frac34,\qquad
  &\widetilde\gamma_1=\frac{5\widetilde n}{24}
                     +\frac5{32}-\frac{\pi^2}{6}.
  \label{eq:sm_gamma}
\end{align}
On an interval with fixed particle content, the solution is
\begin{align}
  C_{\rm eff}^{(g_V)}(\mu)
  &=U^{(g_V)}(\mu,\mu_\pi)\,C_{\rm eff}^{(g_V)}(\mu_\pi),
  \nonumber\\
  U^{(g_V)}(\mu_2,\mu_1)
  &=\exp\!\left[\int_{\mu_1}^{\mu_2}\frac{d\mu'}{\mu'}\,
    \gamma_Z\!\left(\alpha_\chi(\mu')\right)\right].
  \label{eq:sm_evolution}
\end{align}
The single-nucleon kernel \(\widetilde U\) in
Eq.~\eqref{eq:sm_gv_running} uses \(\gamma_{Z=0}\). We evaluate both
kernels with the one-loop running coupling,
\begin{equation}
  \frac{d\alpha_\chi}{d\ln\mu}
  =-\frac{\beta_0}{2\pi}\alpha_\chi^2,\qquad
  \beta_0=-\frac43\widetilde n ,
\end{equation}
where \(\widetilde n=2\) between \(m_\mu\) and \(M_{\pi^\pm}\)
and \(\widetilde n=1\) between \(m_e\) and \(m_\mu\).
The threshold matching for \(\alpha_\chi\) and the closed forms of
the evolution kernels are given in Appendix~E of
Ref.~\cite{PhysRevC.110.055502}.
For each branch we evaluate \(C_{\rm eff}^{(g_V)}\), \(\bar f\), \(\bar\delta'_R\), and \(\widetilde f_E\) at the same external scale.
We take \(\mu=2E_0\) for the central result and repeat the calculation at \(\mu=E_0\) and \(4E_0\) to assess the residual scale dependence.

\subsection{Nonlocal regularization and short-range couplings}
The radial functions above specify the bare operators in coordinate
space. 
Since both chiral $NN$ potentials use nonlocal momentum-space regulators, we adopt the same regulator form for the radiative operators.
Before the VS-IMSRG evolution, we regularize their
relative-momentum matrix elements according to
\begin{equation}
  \langle\mathbf p'|\mathcal V_\Lambda|\mathbf p\rangle
  =f_\Lambda(p')\,
   \langle\mathbf p'|\mathcal V|\mathbf p\rangle\,f_\Lambda(p),
\end{equation}
where $p$ and $p'$ are the magnitudes of the incoming and outgoing
relative momenta in energy units and
\begin{equation}
  f_\Lambda(p)=\exp\!\left[-(p/\Lambda)^{2n}\right].
\end{equation}
We use $(\Lambda,n)=(500~\mathrm{MeV},3)$ for $1.8/2.0$ (EM) and $(\Lambda,n)=(394~\mathrm{MeV},4)$ for
$\Delta\mathrm{NNLO}_{\mathrm{GO}}(394)$. These parameters are those of the underlying $NN$ interactions.

The short-range correction has GT structure. Applying the regulator to
the bare point contact gives
\begin{equation}
 h_{\mathrm{GT},N,\Lambda}^{\mathrm{CT}}
  = -\frac{4\pi}{3}\,g_N\,
    f_\Lambda(\hat p)\,\delta^{(3)}(\mathbf r)\,f_\Lambda(\hat p),
\end{equation}
where $\hat p$ is the magnitude of the relative-momentum operator. The
regulated contact kernel is proportional to $f_\Lambda(p')f_\Lambda(p)$
in momentum space and to $F_\Lambda(r')F_\Lambda(r)$ in coordinate
space, where $F_\Lambda$ is the Fourier transform of $f_\Lambda$.
The short-range $0\nu\beta\beta$ contact operator has been regulated
using the same form~\cite{Wirth2021,Belley2023,Shickele2026}.
The low-energy constants (LECs) $g_{V1}^{NN}$ and $g_{V2}^{NN}$
multiply the short-range counterterms required to renormalize the
magnetic GT contribution~\cite{PhysRevC.110.055502}. In the spectator basis, the two combinations are
\begin{equation}
  g_p=g_{V1}^{NN}+g_{V2}^{NN},\qquad
  g_n=g_{V1}^{NN}-g_{V2}^{NN}.
\end{equation}
The couplings $g_N$ have units of $\mathrm{fm}^3$ in our convention.
The fit uses the dimensionless couplings
$\tilde g_N=g_N/g_{\mathrm{ref}}$, with $g_{\mathrm{ref}}$ defined in
Eq.~\eqref{eq:sm_lec_basis}. For each transition $i$, we evaluate the contribution $d_{N,i}$ to $\bar{\delta}_{\mathrm{NS},i}$
from the evolved contact operator in channel $N$ at $\tilde g_N=1$.
The contact correction for transition $i$ is
$d_{p,i}\tilde g_p+d_{n,i}\tilde g_n$. The responses $d_{N,i}$ depend on the transition. For each Hamiltonian, we fit a single set of parameters $(|V_{ud}|,\tilde g_p,\tilde g_n)$ to the 11 measured
partial half-lives.

\begin{table*}[t]
  \caption{Corrected comparative half-lives $\mathcal{F}t_i$
  in the Hardy--Towner normalization and corresponding $|V_{ud}|_i$
  at $e_{\max}=12$ and $\mu_i=2E_{0,i}$. Parentheses denote
  $1\sigma$ uncertainties in the last digits, obtained by
  propagating the partial-half-life and isospin-breaking
  uncertainties through the fit and individual extractions.
  Asterisks identify the two transitions outside the global fit.}
  \label{tab:sm_ft_per_transition}
  \begin{ruledtabular}
    \begin{tabular}{lrrrr}
      & \multicolumn{2}{c}{1.8/2.0 (EM)}
      & \multicolumn{2}{c}{$\Delta\mathrm{NNLO}_{\mathrm{GO}}(394)$} \\
      \cline{2-3}\cline{4-5}
      Parent nucleus
      & $\mathcal{F}t_i$ (s) & $|V_{ud}|_i$
      & $\mathcal{F}t_i$ (s) & $|V_{ud}|_i$ \\
      \hline
      $^{10}\mathrm{C}$            & $3078.4(61)$  & $0.97276(96)$
                                  & $3075.8(67)$  & $0.97316(107)$ \\
      $^{22}\mathrm{Mg}$           & $3077.4(82)$  & $0.97292(130)$
                                  & $3073.8(87)$  & $0.97349(138)$ \\
      $^{26\mathrm{m}}\mathrm{Al}$ & $3076.5(51)$  & $0.97305(80)$
                                  & $3073.2(58)$  & $0.97357(92)$ \\
      $^{26}\mathrm{Si}$           & $3075.3(73)$  & $0.97324(115)$
                                  & $3071.3(78)$  & $0.97387(124)$ \\
      $^{34}\mathrm{Cl}$           & $3076.6(53)$  & $0.97304(84)$
                                  & $3075.5(60)$  & $0.97322(94)$ \\
      $^{34}\mathrm{Ar}$           & $3075.5(55)$  & $0.97322(88)$
                                  & $3072.6(62)$  & $0.97367(98)$ \\
      $^{46}\mathrm{V}$            & $3079.8(53)$  & $0.97253(84)$
                                  & $3077.1(60)$  & $0.97296(96)$ \\
      $^{46}\mathrm{Cr}^{*}$       & $3145(98)$    & $0.962(15)$
                                  & $3142(98)$    & $0.963(15)$ \\
      $^{50}\mathrm{Mn}$           & $3075.6(52)$  & $0.97320(83)$
                                  & $3073.5(59)$  & $0.97353(94)$ \\
      $^{50}\mathrm{Fe}^{*}$       & $3120(72)$    & $0.966(11)$
                                  & $3118(72)$    & $0.967(11)$ \\
      $^{54}\mathrm{Co}$           & $3073.6(56)$  & $0.97351(88)$
                                  & $3072.5(62)$  & $0.97368(99)$ \\
      $^{62}\mathrm{Ga}$           & $3073.9(82)$  & $0.97346(130)$
                                  & $3074.7(87)$  & $0.97333(138)$ \\
      $^{74}\mathrm{Rb}$           & $3083.8(101)$ & $0.97190(159)$
                                  & $3087.1(105)$ & $0.97138(165)$ \\
    \end{tabular}
  \end{ruledtabular}
\end{table*}

\section{Global fit of the short-range couplings}
\label{sec:sm_lec_fit}
For each chiral interaction, we fit a common $\overline{\mathcal{F}t}$
and two short-range couplings to the measured partial half-lives of
11 superallowed transitions. Our nuclear-structure calculations cover
13 transitions. We exclude $^{46}\mathrm{Cr}$ and $^{50}\mathrm{Fe}$
from the fit because of the large experimental uncertainties in their
partial half-lives.

We express the contact couplings in the proton- and neutron-spectator
basis,
\begin{align}
  \tilde g_p &= \frac{g_{V1}^{NN}+g_{V2}^{NN}}{g_{\rm ref}},
  \qquad
  \tilde g_n = \frac{g_{V1}^{NN}-g_{V2}^{NN}}{g_{\rm ref}},
  \nonumber\\
  g_{\rm ref} &= \frac{(\hbar c)^3}{m_N(2F_\pi)^2}
               = 0.24014~\mathrm{fm}^3 .
  \label{eq:sm_lec_basis}
\end{align}
For transition $i$, the response $d_{N,i}$ is the change in
$\delta_{\mathrm{NS},i}^{(0)}$ when $\tilde g_N$ is increased from
zero to unity with the other coupling held at zero. The nuclear
radiative correction is
\begin{align}
  \bar{\delta}_{\mathrm{NS},i}(\tilde g_p,\tilde g_n)
  &= \delta_{\mathrm{NS},i}^{(0)}(0,0)
     + \overline{\delta_{\mathrm{NS},i}^{E}}
     \nonumber\\
  &\quad + d_{p,i}\tilde g_p + d_{n,i}\tilde g_n .
  \label{eq:sm_contact_response}
\end{align}
The couplings are common to all transitions for a given interaction,
and the transition dependence of $d_{p,i}$ and $d_{n,i}$ allows the
data to constrain different combinations of the two couplings.

We combine the electroweak and phase-space factors into
\begin{equation}
  \bar P_i =
  \bigl[C_{\mathrm{eff},i}^{(g_V)}(\mu_i)\bigr]^2
  \bigl[1+\bar{\delta}'_{R,i}(\mu_i)\bigr]\bar f_i(\mu_i).
\end{equation}
The central fit uses $\mu_i=2E_{0,i}$ and the Hardy--Towner shell-model
values $\bar{\delta}_{C,i}=\delta_{C,i}^{\rm HT}$
from Ref.~\cite{PhysRevC.102.045501}. For a given pair of contact
couplings, the corrected comparative half-life in the Hardy--Towner
normalization is
\begin{align}
  \mathcal{F}t_i(\tilde g_p,\tilde g_n)
  &= C_{\rm HT}\,k\,t_i\,\bar P_i(1-\bar{\delta}_{C,i})
     \nonumber\\
  &\quad\times
     \bigl[1+\bar{\delta}_{\mathrm{NS},i}(\tilde g_p,\tilde g_n)\bigr],
  \label{eq:sm_fit_model}
\end{align}
where $k=G_F^2m_e^5/(\pi^3\ln 2)$ and
$C_{\rm HT}=2912.95~\mathrm{s}$.

We fit $\overline{\mathcal{F}t}$, $\tilde g_p$, and $\tilde g_n$
by minimizing
\begin{equation}
  \chi^2_{\mathcal{F}t}
  = \sum_{i=1}^{11}
    \frac{\bigl[\mathcal{F}t_i(\tilde g_p,\tilde g_n)
          -\overline{\mathcal{F}t}\bigr]^2}
         {\sigma_{\mathcal{F}t_i}^2}.
  \label{eq:sm_lec_chi2}
\end{equation}
At each trial pair of couplings, we evaluate $\mathcal{F}t_i$ and
propagate the partial-half-life and isospin-breaking uncertainties,
treating them as independent within and across transitions,
\begin{equation}
  \frac{\sigma_{\mathcal{F}t_i}^2}{(\mathcal{F}t_i)^2}
  = \left(\frac{\sigma_{t_i}}{t_i}\right)^2
  + \left(\frac{\sigma_{\bar{\delta}_{C,i}}}
                {1-\bar{\delta}_{C,i}}\right)^2 .
\end{equation}
For asymmetric half-life uncertainties, we use the mean of the upper
and lower errors. Both contact couplings vary freely. We obtain
$|V_{ud}|=\sqrt{C_{\rm HT}/\overline{\mathcal{F}t}}$ and propagate the
fit covariance to the extracted quantities. The fit uncertainties are
conditional on the calculated nuclear matrix elements and the central electroweak and phase-space inputs.
At $e_{\max}=12$, the 1.8/2.0 (EM) interaction yields $\overline{\mathcal{F}t}=3076.5(51)~\mathrm{s}$, $\tilde g_p=0.34\pm1.23$, and $\tilde g_n=0.56\pm0.87$, with $\chi^2_{\mathcal{F}t}=5.76$ for eight degrees of freedom.
For $\Delta\mathrm{NNLO}_{\mathrm{GO}}(394)$, we obtain $\overline{\mathcal{F}t}=3073.7(58)~\mathrm{s}$, $\tilde g_p=-1.00\pm1.43$, and $\tilde g_n=0.55\pm1.06$, with $\chi^2_{\mathcal{F}t}=7.65$ for eight degrees of freedom.
The corresponding values of $|V_{ud}|$ are $0.97305(80)$ and
$0.97350(92)$, respectively.

\begin{table}[t]
  \caption{Valence spaces and cores for the transitions studied.}
  \label{tab:sm_valence}
  \begin{ruledtabular}
    \begin{tabular}{lcc}
      Parent mass number \(A\) & Valence space & Core \\
      \hline
      \(10\)        & \(p\)    & \(^{4}\mathrm{He}\)  \\
      \(22\)--\(34\) & \(sd\)   & \(^{16}\mathrm{O}\)  \\
      \(46\)--\(54\) & \(pf\)   & \(^{40}\mathrm{Ca}\) \\
      \(62,\,74\)   & \(1p_{3/2}\),
\(0f_{5/2}\), \(1p_{1/2}\), \(0g_{9/2}\) & \(^{56}\mathrm{Ni}\)
    \end{tabular}
  \end{ruledtabular}
\end{table}

Table~\ref{tab:sm_ft_per_transition} lists the corrected
$\mathcal{F}t_i$ values for all 13 transitions evaluated with the
fitted couplings, together with the individual extractions
$|V_{ud}|_i=\sqrt{C_{\rm HT}/\mathcal{F}t_i}$.
For $^{46}\mathrm{Cr}$ and $^{50}\mathrm{Fe}$, we apply the couplings determined from the 11 fitted transitions.
As a cross-check, we also fit $|V_{ud}|$ and the two contact couplings directly to the reduced rates, following the strategy proposed in Sec.~VIII of Ref.~\cite{PhysRevC.110.055502}.
The $|V_{ud}|$ values inferred from $\overline{\mathcal{F}t}$ differ from the reduced-rate fit by $-2.3\times10^{-6}$ for 1.8/2.0 (EM) and $+2.5\times10^{-7}$ for
$\Delta\mathrm{NNLO}_{\mathrm{GO}}(394)$, both well within the fit uncertainties.
To assess the residual dependence on the external scale, we repeat the fits at $\mu_i=E_{0,i}$ and $4E_{0,i}$. 
At these two scales, we obtain $|V_{ud}|=0.97367$ and $0.97248$, respectively, for 1.8/2.0 (EM), and $0.97408$ and $0.97296$ for $\Delta\mathrm{NNLO}_{\mathrm{GO}}(394)$. 
The resulting shifts relative to the central results at $\mu_i=2E_{0,i}$ are comparable to the fit uncertainties.

\section{VS-IMSRG calculations}

We use two chiral nucleon--nucleon (NN) plus three-nucleon (3N)
Hamiltonians~\cite{HEBELER20211}. The 1.8/2.0 (EM) interaction combines the Entem--Machleidt N$^3$LO NN potential, evolved by the free-space
similarity renormalization group to
$\lambda_{\mathrm{SRG}}=1.8~\mathrm{fm}^{-1}$, with an N$^2$LO 3N interaction regulated at $\Lambda_{3N}=2.0~\mathrm{fm}^{-1}$
\cite{PhysRevC.68.041001,PhysRevC.83.031301}.
The 3N couplings $c_D$ and $c_E$ are fitted to the triton binding energy and the $^{4}\mathrm{He}$ point-proton radius.
The $\Delta\mathrm{NNLO}_{\mathrm{GO}}(394)$ Hamiltonian includes explicit $\Delta(1232)$ degrees of freedom and uses a momentum
cutoff of $394~\mathrm{MeV}$. Its NN and 3N couplings were optimized jointly using NN scattering data, few-nucleon observables,
and nuclear-matter constraints~\cite{PhysRevC.102.054301}.
We use this Hamiltonian at its original resolution.

For each transition and chiral interaction, we construct a Hartree--Fock basis from spherical harmonic-oscillator states with
\(\hbar\omega=16~\mathrm{MeV}\) and \(e=2n+\ell\leq e_{\max}\).
We normal order with respect to a reference with the proton and neutron numbers of the parent nucleus. We include the three-nucleon interaction in the normal-ordered two-body approximation and restrict its input matrix elements to \(e_1+e_2+e_3\leq E_{3\max}=24\).
We present results at \(e_{\max}=12\) and compare them with calculations at \(e_{\max}=10\) to assess the sensitivity to the single-particle truncation.

\begin{table*}[t]
  \caption{Individual contributions to the nuclear radiative
  correction for $^{10}\mathrm{C}$ in units of $10^{-3}$, with
  both contact couplings set to zero. The VS-IMSRG results use
  $e_{\max}=12$ and $\mu=2E_0$ for the energy-dependent term.
  The GFMC magnetic GT, tensor, and spin--orbit contributions
  are obtained from Table~I of Ref.~\cite{l863-z5rj} using its
  Eq.~(3). The GFMC subtotals, Fermi contributions, and
  zero-contact totals follow from Table~V of that work.
  The table lists central values.}
  \label{tab:sm_c10_gfmc}
  \begin{ruledtabular}
    \begin{tabular}{lrrrrrr}
      & \multicolumn{2}{c}{VS-IMSRG}
      & \multicolumn{4}{c}{GFMC} \\
      \cline{2-3}\cline{4-7}
      Contribution
      & $1.8/2.0$ (EM) & $\Delta\mathrm{NNLO}_{\mathrm{GO}}(394)$
      & NV2+3-Ia & NV2+3-Ia$^{\star}$ & AV18+UX & AV18+IL7 \\
      \hline
      Magnetic GT, $p$ spectator
        & $-4.18$ & $-3.92$ & $-5.24$ & $-4.94$ & $-4.63$ & $-5.00$ \\
      Magnetic GT, $n$ spectator
        & $+0.80$ & $+0.90$ & $+0.83$ & $+0.75$ & $+0.61$ & $+0.70$ \\
      Magnetic tensor, $p+n$
        & $+0.08$ & $+0.12$ & $+0.02$ & $0.00$  & $0.00$  & $+0.02$ \\
      Spin--orbit (relative and pair CM)
        & $-0.06$ & $-0.10$ & $-0.05$ & $-0.06$ & $-0.04$ & $-0.04$ \\
      Magnetic and spin--orbit subtotal
        & $-3.36$ & $-2.99$ & $-4.43$ & $-4.25$ & $-4.06$ & $-4.32$ \\
      Order-$\alpha^2$ Fermi
        & $-0.12$ & $-0.12$ & $-0.11$ & $-0.16$ & $-0.20$ & $-0.15$ \\
      $\delta_{\mathrm{NS}}^{(0)}$ at vanishing contact couplings
        & $-3.48$ & $-3.11$ & $-4.54$ & $-4.41$ & $-4.26$ & $-4.47$ \\
      \hline
      Energy-dependent Fermi
        & $+1.01$ & $+0.99$ & $+0.97$ & $+1.08$ & $+1.17$ & $+1.06$ \\
    \end{tabular}
  \end{ruledtabular}
\end{table*}

\begin{figure*}[t]
  \centering
  \includegraphics[width=\textwidth]{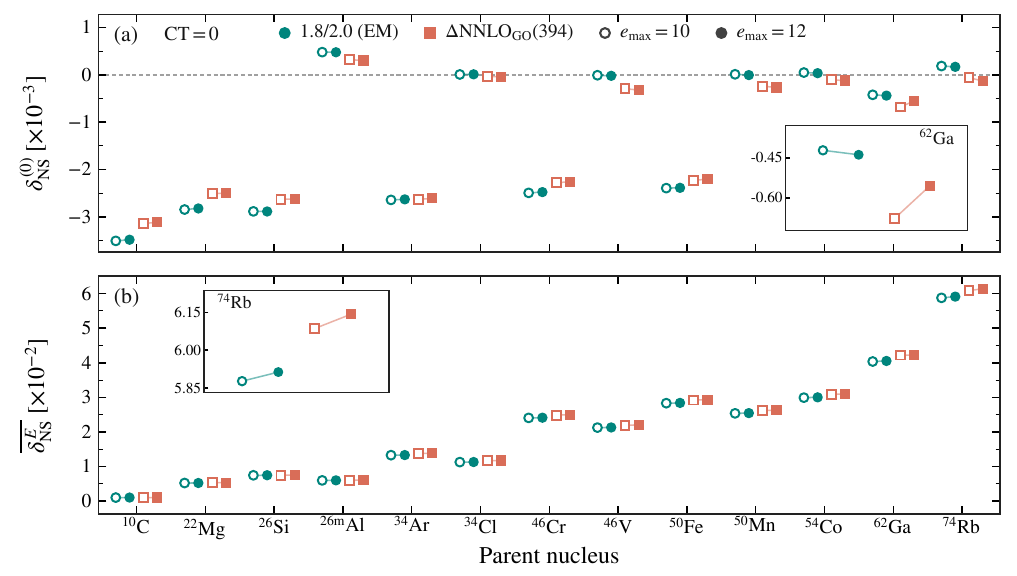}
  \caption{Single-particle basis dependence of the nuclear radiative
  corrections. Panel (a) shows the energy-independent correction at
  vanishing contact couplings, and panel (b) shows the energy-dependent
  Fermi contribution. Open and filled symbols denote $e_{\max}=10$
  and 12, respectively. The insets enlarge the results for
  $^{62}\mathrm{Ga}$ in (a) and $^{74}\mathrm{Rb}$ in (b).}
  \label{fig:sm_emax_stability}
\end{figure*}

Table~\ref{tab:sm_valence} lists the valence spaces and their closed-shell cores. 
We use \texttt{IMSRG++}~\cite{IMSRGpp} to decouple the valence spaces
listed in Table~\ref{tab:sm_valence}. Starting from the normal-ordered
Hamiltonian \(H(0)\), we define \(H(s)=U(s)H(0)U^\dagger(s)\), with
\(s\) the flow parameter. The Hamiltonian satisfies
\begin{equation}
  \frac{dH(s)}{ds}=[\eta(s),H(s)], \qquad
  \eta(s)=\frac{dU(s)}{ds}U^\dagger(s).
  \label{eq:sm_vs_flow}
\end{equation}
We use an anti-Hermitian arctangent generator in each stage of the
flow, first to decouple the closed-shell core and then to suppress
matrix elements of \(H(s)\) connecting valence configurations to the
excluded space.
In the Magnus formulation~\cite{PhysRevC.92.034331}, the Hamiltonian flow determines the transformation used to evolve every radiative
operator \(O_X\)~\cite{PhysRevC.96.034324}. We apply the Magnus factors in the order generated by the flow. 
For a single factor \(e^\Omega\), with \(\Omega^\dagger=-\Omega\), the transformed operator \(O_X'\) follows from the Baker--Campbell--Hausdorff expansion
\begin{align}
  O_X' &= e^\Omega O_X e^{-\Omega} \nonumber\\
       &= O_X+[\Omega,O_X]
          +\tfrac{1}{2}[\Omega,[\Omega,O_X]]+\cdots .
  \label{eq:sm_vs_transform}
\end{align}
In the IMSRG(2) approximation, we truncate each commutator at
normal-ordered two-body rank. For each charge-changing operator, we
retain both the evolved two-body terms and any one-body terms induced
by normal ordering and the flow. Their matrix elements connecting
the parent and daughter valence configurations define \(O_{X,\rm eff}\).
Figure~\ref{fig:sm_emax_stability} compares the radiative corrections at \(e_{\max}=10\) and 12 for fixed \(\hbar\omega=16~\mathrm{MeV}\) and \(E_{3\max}=24\). At vanishing contact couplings, the ordering of \(\delta_{\mathrm{NS}}^{(0)}\) within the four mirror pairs at \(A=26\), 34, 46, and 50 persists at both cutoffs: for either interaction, the correction is more negative for the \(T_z=-1\) parent than for its \(T_z=0\) partner. The individual operator contributions can nevertheless be more sensitive to the basis size than their sum. 
The largest shift in panel (a), \(+1.24\times10^{-4}\) for \(^{62}\mathrm{Ga}\) with \(\Delta\mathrm{NNLO}_{\mathrm{GO}}(394)\), illustrates this cancellation. 
Increasing \(e_{\max}\) changes the relative and pair center-of-mass spin--orbit contributions by \(+3.56\times10^{-3}\) and \(-3.47\times10^{-3}\), respectively. Their net change of \(+9.02\times10^{-5}\) accounts for about 70\% of the total shift.
For the energy-dependent Fermi contribution in panel (b), the kinematic factors are fixed for each transition, so the fractional change with \(e_{\max}\) directly measures the basis dependence of
\(M_{\mathrm{F},p}^{E}\). 
This matrix element probes the proton-spectator pair transition density with a radial kernel proportional to \(r\). 
Its largest relative change occurs for \(^{74}\mathrm{Rb}\), reaching \(0.61\%\) with 1.8/2.0 (EM) and \(0.93\%\) with \(\Delta\mathrm{NNLO}_{\mathrm{GO}}(394)\).
The nearly sixtyfold increase in the Fermi correction from \(^{10}\mathrm{C}\) to \(^{74}\mathrm{Rb}\) is thus reproduced at both basis sizes within the IMSRG(2) approximation.

\section{Comparison with GFMC for $^{10}\mathrm{C}$}
The GFMC calculations of King \textit{et al.}~\cite{l863-z5rj}
provide a light-nucleus benchmark for our VS-IMSRG results.
As shown in Table~\ref{tab:sm_c10_gfmc}, both VS-IMSRG interactions
give an energy-dependent Fermi contribution for \(^{10}\mathrm{C}\)
within the range spanned by the four GFMC central values.
At vanishing contact couplings, both interactions give a less negative
\(\delta_{\mathrm{NS}}^{(0)}\) than GFMC. Its order-\(\alpha^2\)
Fermi contribution lies within the GFMC range. The largest difference
occurs in the proton-spectator magnetic Gamow--Teller (GT) term,
which is less negative in VS-IMSRG by
\((0.45\text{--}1.32)\times10^{-3}\). This term accounts for more
than half of the difference in \(\delta_{\mathrm{NS}}^{(0)}\) in
each pairwise comparison. Increasing \(e_{\max}\) from 10 to 12
changes this term by at most \(3.4\times10^{-5}\), with the
IMSRG(2) truncation held fixed.
Both methods yield a small net spin--orbit contribution because
the relative and pair center-of-mass terms largely
cancel~\cite{l863-z5rj}. For example, with 1.8/2.0 (EM), these
terms contribute \(+0.93\times10^{-3}\) and \(-0.99\times10^{-3}\),
respectively, leaving a net contribution of \(-0.06\times10^{-3}\).

The magnetic GT and energy-dependent Fermi operators probe different
aspects of the two-nucleon transition density. Their bare radial
kernels weight the spin-dependent pair density by \(1/r\) and the
spin-independent pair density by \(r\), respectively.
Table~IV of Ref.~\cite{l863-z5rj} illustrates this difference in
a variational Monte Carlo calculation with the NV2+3-Ia Hamiltonian.
Removing one-pion-exchange correlations from the trial wave functions
reduced the magnitude of \(M_{\mathrm{GT},p}^{\mathrm{mag}}\) by
about \(22\%\) and changed \(M_{\mathrm{F},p}^{E}\) by less than
\(1\%\). This sensitivity suggests that differences in spin-dependent
pair correlations could contribute to the discrepancy in the magnetic
GT term. At vanishing contact couplings, this term also depends on
the ultraviolet regulator. The effect of the IMSRG(2) truncation
could be tested by retaining higher-body terms at fixed Hamiltonian
and regulated transition operator.

\begin{figure}[t]
  \centering
  \includegraphics[width=\columnwidth]{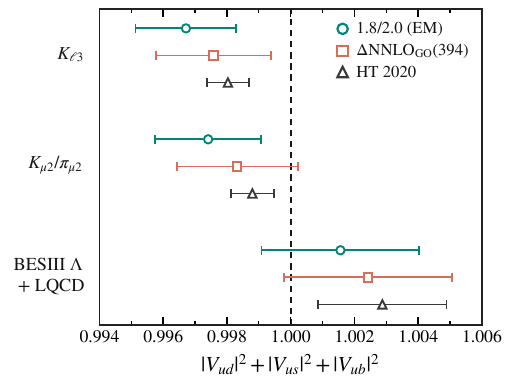}
  \caption{CKM first-row sum for each pairing of a nuclear $|V_{ud}|$ determination with the indicated strange-sector constraint. Error bars show propagated $1\sigma$ uncertainties.
  We use the fit uncertainties for VS-IMSRG and the quoted total uncertainty for Hardy--Towner. The dashed line marks $S=1$.}
  \label{fig:sm_ckm_unitarity}
\end{figure}

\section{First-row CKM unitarity}
\label{sec:sm_ckm}
We evaluate the first-row sum \(S=|V_{ud}|^2+|V_{us}|^2+|V_{ub}|^2\) by pairing each nuclear determination of \(|V_{ud}|\) with each strange-sector constraint in Fig.~\ref{fig:ckm}. 
We fix \(|V_{ub}|^2=1.7\times10^{-5}\) and propagate the nuclear and strange-sector uncertainties as independent within each pairing. For \(K_{\mu2}/\pi_{\mu2}\), the measured quantity is the ratio \(r=|V_{us}|/|V_{ud}|\), so we use
\(S=(1+r^2)|V_{ud}|^2+|V_{ub}|^2\).
Figure~\ref{fig:sm_ckm_unitarity} shows that both kaon inputs give \(S<1\) for the central values of both VS-IMSRG extractions.
The largest deficit occurs with \(K_{\ell3}\). Our lower central values of \(|V_{ud}|\) place \(S\) farther below unity than the Hardy--Towner determination does. With the quoted fit uncertainties, however, the deficits are \(2.1\sigma\) for 1.8/2.0 (EM) and \(1.3\sigma\) for \(\Delta\mathrm{NNLO}_{\mathrm{GO}}(394)\), compared with \(3.0\sigma\) using the published Hardy--Towner uncertainty~\cite{PhysRevC.102.045501}. The leptonic ratio \(K_{\mu2}/\pi_{\mu2}\) implies \(|V_{us}|\simeq0.225\) for either interaction, bringing both sums closer to unity. For both kaon inputs, the uncertainty in the nuclear \(|V_{ud}|\) accounts for about \(98\%\) of the propagated variance in our first-row sums.
The BESIII \(\Lambda\)-decay determination with lattice-QCD form factors gives a larger central value of \(|V_{us}|\) than \(K_{\ell3}\)~\cite{BESIIILambda26,PDG26Cabibbo}. At fixed \(|V_{ud}|\), this change alone raises \(S\) by \(0.2339^2-0.22330^2=4.85\times10^{-3}\). 
The resulting sums lie \(0.6\sigma\) and \(0.9\sigma\) above unity for 1.8/2.0 (EM) and \(\Delta\mathrm{NNLO}_{\mathrm{GO}}(394)\), respectively.
Here the uncertainties from the hyperon and nuclear inputs are comparable, and both determinations remain consistent with \(S=1\)


\end{document}